\documentclass[nolineno,a4paper,english,numberwithinsect]{socg-lipics-v2021}
\DOIPrefix{}
\usepackage{etoolbox}

\usepackage{tikz}

\title{Maximum \texorpdfstring{$d$}{d}-Clique in Unit Disk Graphs: A Constant-Factor Approximation Algorithm for Arbitrary \texorpdfstring{$d$}{d}}
\titlerunning{Approximating Maximum \texorpdfstring{$d$}{d}-Clique in Unit Disk Graphs}
\author{Gautam K. Das}
{Department of Mathematics, Indian Institute of Technology Guwahati, India}
{gkd@iitg.ac.in}{}{}

\author{Kaustav Paul\footnote{Corresponding author.}}
{Tel Aviv University, Tel Aviv, Israel}
{kaustav@tauex.tau.ac.il}{}{}
\authorrunning{G. K. Das and K. Paul}
\Copyright{Gautam K. Das and Kaustav Paul}

\newcommand{\dc}{\textsc{Max-$d$-Clique}}
\newcommand{\dcc}{\textsc{Max-$d$-Club}}

\begin{document}
\maketitle

\begin{abstract}
Given a graph $G=(V,E)$, a $d$-clique is a set $T\subseteq V$ such that every pair of vertices in $T$ is at distance at most $d$ in $G$. The problem of finding a maximum $d$-clique in a given graph is known as \dc~ problem. The \dc~admits an $O(\sqrt{n})$-approximation on general $n$-vertex graphs for every $d\ge 2$. For each fixed $d\ge 2$, approximating the problem within a factor of $n^{1/2-\varepsilon}$ is NP-hard for every $\varepsilon>0$
(Asahiro et al. \emph{Algorithmica} 2018).
Abu-Affash et al.\ (SoCG'18, \emph{Discrete $\&$ Computational Geometry} 2021) left open the question of whether the maximum $d$-clique problem on unit disk graphs admits a polynomial-time
approximation algorithm with a constant approximation factor independent of $d$. Very recently, Abu-Affash et al. (CCCG'25) gave a $3/2$-approximation algorithm for $d=2$ on unit disk graphs and again asked the question for $d\ge 3$. Hence, the existence of an approximation algorithm with a constant factor independent of $d$ remained open for quite a few years.

In this work, we first show that a simple algorithm that returns a largest ball of radius $\lfloor d/2\rfloor$ achieves an
approximation factor of $13.2$ for even $d$ and $250.8$ for odd $d\ge 3$, for \dc. We then design a polynomial-time $13.2$-approximation algorithm for odd $d\ge 3$, thereby establishing a uniform $13.2$-approximation ratio for every $d\ge 2$. Both algorithms only use the adjacency-list representation of the input graph.
\end{abstract}

\section{Introduction}

Finding large groups of closely connected vertices is a fundamental
problem in network analysis. One of the simplest mathematical models
for such a group in graph theory is a clique, which requires every pair of vertices
in the group to be adjacent. In many applications, however, this
requirement may be too restrictive. For example, in a communication
network, two stations may communicate through a small number of
intermediate stations even when they are outside each other's
transmission range. This observation motivates several relaxations
of the classical clique problem, particularly those based on the
distance between vertices. The study of distance-based clique
relaxations dates back to the work of Luce~\cite{Luce1950}.
We refer the reader to~\cite{PYB2013} for a detailed discussion
of clique relaxation models and their applications.

In this paper, we consider one such relaxation, known as a
\emph{$d$-clique}. Given an undirected graph $G=(V,E)$ and a positive
integer $d$, a set $T\subseteq V$ is a $d$-clique if
$\operatorname{dist}_G(u,v)\le d$ for every pair of vertices
$u,v\in T$, where $\operatorname{dist}_G(u,v)$ denotes the number of edges on a shortest path between $u$ and $v$ in $G$. We set $\operatorname{dist}_G(u,v)=\infty$ if no such path exists. The objective of the \dc{} problem is to find a $d$-clique of maximum cardinality. We denote the size of a maximum $d$-clique by $\operatorname{OPT}^{\mathrm{clq}}_d(G)$.
For $d=1$, this problem is equivalent to finding a maximum clique in a graph.

A closely related notion is that of a $d$-club, introduced by Mokken~\cite{Mokken1979} in the study of cohesive groups in social networks; see also the related clique relaxation studied by Alba~\cite{Alba1973}. A vertex set $T$ is a $d$-club if the diameter of the subgraph induced on $T$ (i.e. $G[T]$), is at most $d$.
The distinction between these two notions lies in how the distances are measured. For a $d$-clique, a shortest path between
two vertices of $T$ may pass through vertices outside $T$, whereas
a $d$-club requires paths of length at most $d$ within $G[T]$. The optimization problem is known as \dcc. Hence, every $d$-club is a $d$-clique, but the converse need not hold. Thus, a maximum $d$-clique may be larger than a maximum $d$-club.

Both optimization problems are NP-hard on general graphs for
every fixed integer $d\ge 2$: (see~\cite{BBT2005}
for \dc, and~\cite{BLP2002} for \dcc). The authors of~\cite{ADMSS2018} proved that, for every integer $d\ge 2$, both problems admit polynomial-time $O(\sqrt{n})$-\allowbreak approximation algorithms on $n$-vertex graphs. They also showed that, for every fixed $d\ge 2$, approximating either problem within a factor of $n^{1/2-\varepsilon}$ is NP-hard for every $\varepsilon>0$. These results motivate the study of graph classes whose structural properties may allow substantially better approximation ratios.

We study the \dc~ on unit disk graphs. A graph $G=(V,E)$ is a unit disk graph if each vertex $v\in V$ can be represented by a point $p_v$ in $\mathbb{R}^2$ such that two
distinct vertices $u$ and $v$ are adjacent if and only if $\|p_u-p_v\|\le 1$. Unit disk graphs arise naturally in the study of wireless communication networks, where stations have a common transmission range~\cite{CCJ1990}.

For unit disk graphs, a maximum $1$-clique can be computed in polynomial time \cite{CCJ1990}. They designed the algorithm when a geometric representation of the graph is available. Later, authors in~\cite{RS2003} gave a polynomial-time algorithm that works directly with the adjacency representation of the graph.
This naturally raises the question of whether the geometric properties that make the maximum clique problem tractable on
unit disk graphs also help in solving or approximating its distance-based relaxations.

For $d=2$, Pattillo et al.~\cite{PWB2014} showed that every $2$-clique in a unit disk graph can be dominated by four vertices
and used this result to design a $2$-approximation algorithm. More recently, Abu-Affash et al.~\cite{ACL2025,AL2026} showed
that three vertices suffice to dominate any $2$-clique, thereby improving the approximation factor to $3/2$.

An important development for arbitrary values of $d$ was the work presented in~\cite{ACMMS2018,ACMMS2021}, which appeared at SoCG 2018 and subsequently in \emph{Discrete $\&$ Computational
Geometry} in 2021. The authors designed a polynomial-time approximation algorithm for \dcc~ in unit disk graphs with an
approximation factor independent of $d$. Their algorithm is particularly simple. For even $d$, it returns a largest ball of radius $d/2$. For odd $d$, their analysis reduces the problem to the even case. Despite the close relationship between the two problems, they explicitly left open the problem of approximating \dc~ on unit disk graphs.

In~\cite{ACMMS2018}, authors observed that an $O(d^2)$-approximation for \dcc~ on unit disk graphs can be obtained by computing a maximum ordinary clique. Their argument is based on the fact that any $d$-club can be covered by $O(d^2)$ ordinary cliques. The same argument extends to the maximum $d$-clique problem. Indeed, since every edge of a unit disk graph has Euclidean length at most one, the points representing the vertices of any $d$-clique have pairwise Euclidean distance at most $d$. These points lie inside a square of side length $d$, which can be partitioned into $O(d^2)$ equal side length squares, such that each square has diagonal length at most one. The vertices represented by points in each cell induce a $1$-clique. Consequently, returning a maximum $1$-clique gives an $O(d^2)$-approximation for \dc~ as well.

Hence, the challenge is to obtain an approximation factor that remains bounded as $d$ increases. The approximation problem
posed in~\cite{ACMMS2018,ACMMS2021} was reiterated for $d\ge 3$ at CCCG 2025~\cite{ACL2025}. In this work, we address
the following open question:

\medskip
\noindent\fbox{
    \begin{minipage}{0.96\linewidth}
    \textbf{Open question (\cite{ACL2025,ACMMS2018,ACMMS2021})}\\
    Does there exist a polynomial-time approximation algorithm
    for the \dc~  on unit disk graphs with
    an approximation factor bounded by an absolute constant independent of $d$?
    \end{minipage}
}

\subsection{Our contributions}

We answer the above question affirmatively by establishing a $13.2$-approximation guarantee for maximum $d$-clique on unit disk graphs for every integer $d\ge 2$. Our contributions are twofold.

\begin{itemize}
    \item We revisit the algorithmic approach presented in~\cite{ACMMS2018,ACMMS2021} and show that returning a largest ball of radius $\lfloor d/2\rfloor$ gives a
    $13.2$-approximation for even $d$ and a
    $250.8$-approximation for odd $d\ge 3$.

    The novelty of this result lies in its analysis. We combine the geometric crossing properties of unit disk
    graphs used in~\cite[Lemmas~1, 7 and 13]{ACMMS2018} with the strong Hanani--Tutte theorem~\cite{FKP2017} and a probabilistic argument to show
    that, for even $d=2r$, some radius-$r$ ball contains at least $5/66$ of the vertices of a maximum $d$-clique.
    For odd $d$, we combine this result with a covering argument based on a classical packing theorem of Bateman and
    Erd\H{o}s~\cite{BatemanErdos1951}. This is given in Section \ref{sec:simple-algo}.

    \item Our main technical contribution is to improve the approximation factor for odd $d$ from $250.8$ to $13.2$. To achieve this, we consider a more general family of candidates obtained by taking radius-$\lfloor d/2\rfloor$ neighborhoods of carefully chosen cliques associated with the edges of the graph. We show that the probabilistic analysis developed for the even case extends to this family of candidates, giving the same approximation factor of $13.2$. Although the construction of these candidates relies on the geometric representation of the graph, we show how to achieve the same approximation ratio without access to such a representation, using the co-bipartite neighborhood edge elimination ordering of unit disk graphs, given in~\cite{RS2003}. Together, these results establish a polynomial-time $13.2$-approximation algorithm for maximum $d$-clique on unit disk graphs for every $d\geq 2$. This is given in Section \ref{sec:odd-represented}.
\end{itemize}

Both algorithms are deterministic and require only the adjacency
lists of the input graph. The unit disk representation is used
solely in the analysis. Furthermore, the vertex sets returned by
our algorithms induce subgraphs of diameter at most $d$.
Thus, our algorithms provide the same approximation ratio for maximum $d$-club as well.

Without loss of generality, we assume that the graphs considered in this paper are connected unit disk graphs with at least two vertices. 

\section{The simple largest \texorpdfstring{$\lfloor d/2\rfloor$}{floor(d/2)}-ball algorithm}
\label{sec:simple-algo}

Let $G=(V,E)$ be a connected unit disk graph with at least two vertices and $r=\lfloor d/2\rfloor$. We assume $d\ge2$. For a vertex $v$, define the ball of radius $r$ with center $v$ as:
$$
    B_G(v,r)=\{x\in V:\operatorname{dist}_G(v,x)\le r\}.
$$

We show that returning a largest ball $B_G(v,r)$ gives a constant-factor approximation for the \dc. Such a ball can be found by running breadth-first search from every vertex. Every radius-$r$ ball induces a subgraph of diameter at most $2r\le d$. Thus every such ball is a feasible solution, and it suffices to show that one of the balls contains a constant fraction of the vertices of a maximum $d$-clique.

\subsection{$d$ is even}
\label{subsec:even-midpoint-balls}

Throughout this subsection, we assume $d=2r$, and $T$ is a $d$-clique of $G$ with $|T|\ge 2$. Hence,
$$
    \operatorname{dist}_G(a,b)\le 2r
    \qquad\text{for all }a,b\in T.
    \label{eq:even-terminal-condition}
$$

For each unordered pair $\{a,b\}\subseteq T$, fix a shortest path $P_{ab}$ in $G$. If this path has $k\le2r$ edges, choose
the vertex after $\lfloor k/2\rfloor$ edges as its middle vertex
$m_{ab}$. Both terminal-to-middle subpaths have at most $\lceil k/2\rceil\le r$ edges. The two \emph{arms} of $P_{ab}$ are its subpaths from $a$ to $m_{ab}$ and from $b$ to $m_{ab}$, each having at most $r$ edges. 

Define $A_{ab}=B_G(m_{ab},r)$. Note that
$$
    \{a,b\}\subseteq V(P_{ab})\subseteq A_{ab}.
    \label{eq:even-path-containment}
$$
Hence, for each pair $\{a,b\}\subseteq T$, we define the \emph{candidate} $A_{ab}$. 

For the analysis, we use a unit disk representation  of $G$ such that every vertex $v$ in $G$ represents a distinct \emph{vertex point} $p_v$ in $\mathbb{R}^2$ and no three vertex points are collinear in $\mathbb{R}^2$. Any point in $\mathbb{R}^2$ which does not represent a vertex is called a \emph{simple point}. The Euclidean distance between two points $x,y\in\mathbb{R}^2$ is denoted by $\|x-y\|$. 

Thus, for distinct vertices $a,b\in V(G)$,
$$
    ab\in E(G)\quad\Longleftrightarrow\quad
    \|p_a-p_b\|\le 1.
$$
For vertex points $p_x$ and $p_y$, let $p_xp_y$ denote the closed straight-line segment joining them. Draw each edge $xy$ as the segment $p_xp_y$ and let $\gamma(P)$ denote the resulting polygonal trace of a path $P$, (a single vertex point if $P$ has length zero). We use these notations in Section \ref{sec:odd-represented} as well. The switching argument below uses the crossing properties of unit disk graphs from~\cite[Lemmas~1 and~7]{ACMMS2018}.

\begin{lemma}[Switching lemma]
\label{lem:even-switch}
Let $P$ be an $a$--$x$ path and $Q$ a $b$--$y$ path in $G$, each with at most $r$ edges. If $\gamma(P)$ and $\gamma(Q)$ intersect, then
$$
    \operatorname{dist}_G(a,y)\le r
    \qquad\text{or}\qquad
    \operatorname{dist}_G(b,x)\le r.
$$
\end{lemma}

\begin{proof}
Let, $P$ and $Q$ share a vertex $m$.
Follow $P$ from $a$ to $m$ and then $Q$ from $m$ to $y$ to obtain an $a$--$y$ walk. Likewise, follow $Q$ from $b$
to $m$ and then $P$ from $m$ to $x$ to obtain a $b$--$x$ walk.
Exchanging the suffixes in this way preserves the sum of the lengths, so the two walks have total length at most $2r$. At least one therefore has length at most $r$, which proves the lemma in this case.

\begin{figure}[h!]
\centering

\newcommand{\switchcoordinates}{
    \coordinate (a)  at (-.90,.12);
    \coordinate (u)  at (-.24,0);
    \coordinate (up) at (.68,0);
    \coordinate (x)  at (1.05,.16);
    \coordinate (b)  at (-.18,-.92);
    \coordinate (v)  at (0,-.42);
    \coordinate (vp) at (0,.50);
    \coordinate (y)  at (.12,.92);
    \coordinate (q)  at (0,0);
}

\tikzset{
    switchpanel/.style={
        x=2.5cm,y=2.5cm,
        every node/.style={font=\small},
        line cap=round,line join=round
    },
    pathP/.style={blue!70!black,thick},
    pathQ/.style={orange!85!black,thick},
    shortcut/.style={green!50!black,thick,densely dotted}
}

\begin{minipage}[t]{0.48\linewidth}
\centering
\begin{tikzpicture}[switchpanel]
    \switchcoordinates

    \draw[pathP,dashed] (a)--(u) (up)--(x);
    \draw[pathP] (u)--(up);
    \draw[pathQ,dashed] (b)--(v) (vp)--(y);
    \draw[pathQ] (v)--(vp);

    \draw[shortcut] (u)--(v);
    \draw[shortcut] (u)--(vp);

    \fill (a)  circle (1.5pt) node[left] {$p_a$};
    \fill (x)  circle (1.5pt) node[right] {$p_x$};
    \fill (b)  circle (1.5pt) node[below] {$p_b$};
    \fill (y)  circle (1.5pt) node[above] {$p_y$};
    \fill (u)  circle (1.8pt) node[above left] {$p_u$};
    \fill (up) circle (1.5pt) node[below] {$p_{u'}$};
    \fill (v)  circle (1.5pt) node[right] {$p_v$};
    \fill (vp) circle (1.5pt) node[left] {$p_{v'}$};
    \fill (q)  circle (1.2pt) node[below right] {$q$};

    \node[blue!70!black] at (-.65,.38) {$P$};
    \node[orange!85!black] at (.35,-.73) {$Q$};
\end{tikzpicture}

\smallskip
(a) Crossing edges and the edges $uv,uv'$.
\end{minipage}
\hfill
\begin{minipage}[t]{0.48\linewidth}
\centering
\begin{tikzpicture}[switchpanel]
    \switchcoordinates

    \draw[pathP,dashed] (a)--(u);
    \draw[pathP] (u)--(vp);
    \draw[pathP,dashed] (vp)--(y);

    \draw[pathQ,dashed] (b)--(v);
    \draw[pathQ] (v)--(u)--(up);
    \draw[pathQ,dashed] (up)--(x);

    \fill (a)  circle (1.5pt) node[left] {$p_a$};
    \fill (x)  circle (1.5pt) node[right] {$p_x$};
    \fill (b)  circle (1.5pt) node[below] {$p_b$};
    \fill (y)  circle (1.5pt) node[above] {$p_y$};
    \fill (u)  circle (2pt) node[above left] {$p_u$};
    \fill (up) circle (1.5pt) node[below] {$p_{u'}$};
    \fill (v)  circle (1.5pt) node[right] {$p_v$};
    \fill (vp) circle (1.5pt) node[left] {$p_{v'}$};

    \node[blue!70!black] at (-.55,.63)
        {$a$--$y$ walk};
    \node[orange!85!black] at (.48,-.65)
        {$b$--$x$ walk};
\end{tikzpicture}

\smallskip
(b) Exchanging the suffixes at $u$.
\end{minipage}

\caption{(a) The edge segments $p_up_{u'}$ and $p_vp_{v'}$
cross at $q$. Since $p_u$ is the closest endpoint to $q$,
both $uv$ and $uv'$ are edges of $G$, shown by green
dotted segments.
(b) After replacing $vv'$ by the two-edge walk $(v,u,v')$
and exchanging the suffixes at $u$, we obtain an $a$--$y$
walk (blue) and a $b$--$x$ walk (orange), whose combined
length is at most $2r+1$. Dashed segments represent
subpaths.}
\label{fig:switching-lemma}
\end{figure}
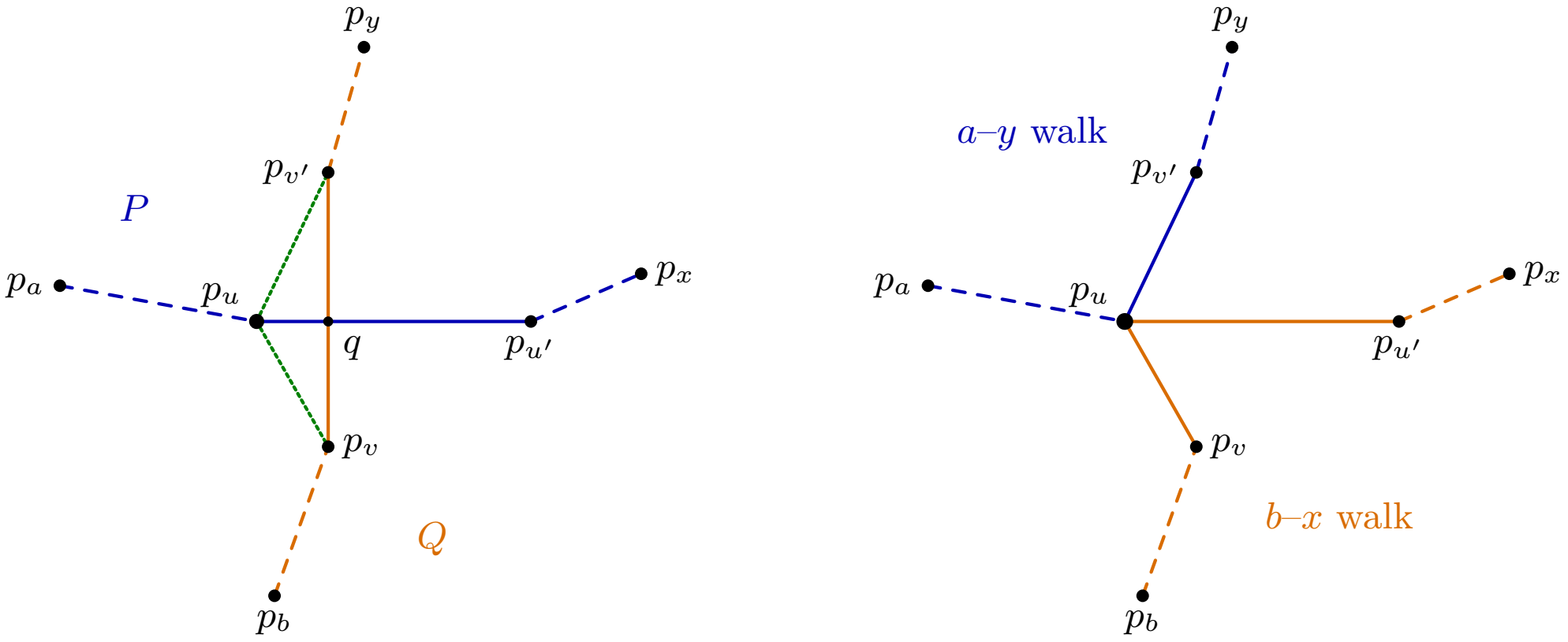

Suppose now that $P$ and $Q$ have no common vertex. Hence, the intersection occurs at a simple point $q$ where two edge segments cross. By symmetry, let these
segments be $p_up_{u'}$ for an edge $uu'$ of $P$ and
$p_vp_{v'}$ for an edge $vv'$ of $Q$, with $p_u$ a closest
point to $q$ among the four endpoints. Then
$$
    \|p_u-p_v\|
    \le \|p_u-q\|+\|q-p_v\|
    \le \|p_{v'}-q\|+\|q-p_v\|
    = \|p_{v'}-p_v\|
    \le 1.
$$
Exchanging $v$ and $v'$ in this inequality gives $\|p_u-p_{v'}\|\le 1$. Thus both $uv$ and $uv'$ are edges of $G$. See Figure \ref{fig:switching-lemma}(a), for better understanding.

Replace the edge $vv'$ in $Q$ by the two-edge detour through $u$. The resulting walk and $P$ now meet at $u$, and their total length is at most $2r+1$. Exchanging their suffixes at $u$ gives an $a$--$y$ walk and a $b$--$x$ walk with the same total length. Since the lengths are integers, at least one is at most $r$, as required. See Figure \ref{fig:switching-lemma}(b), for better understanding.
\end{proof}

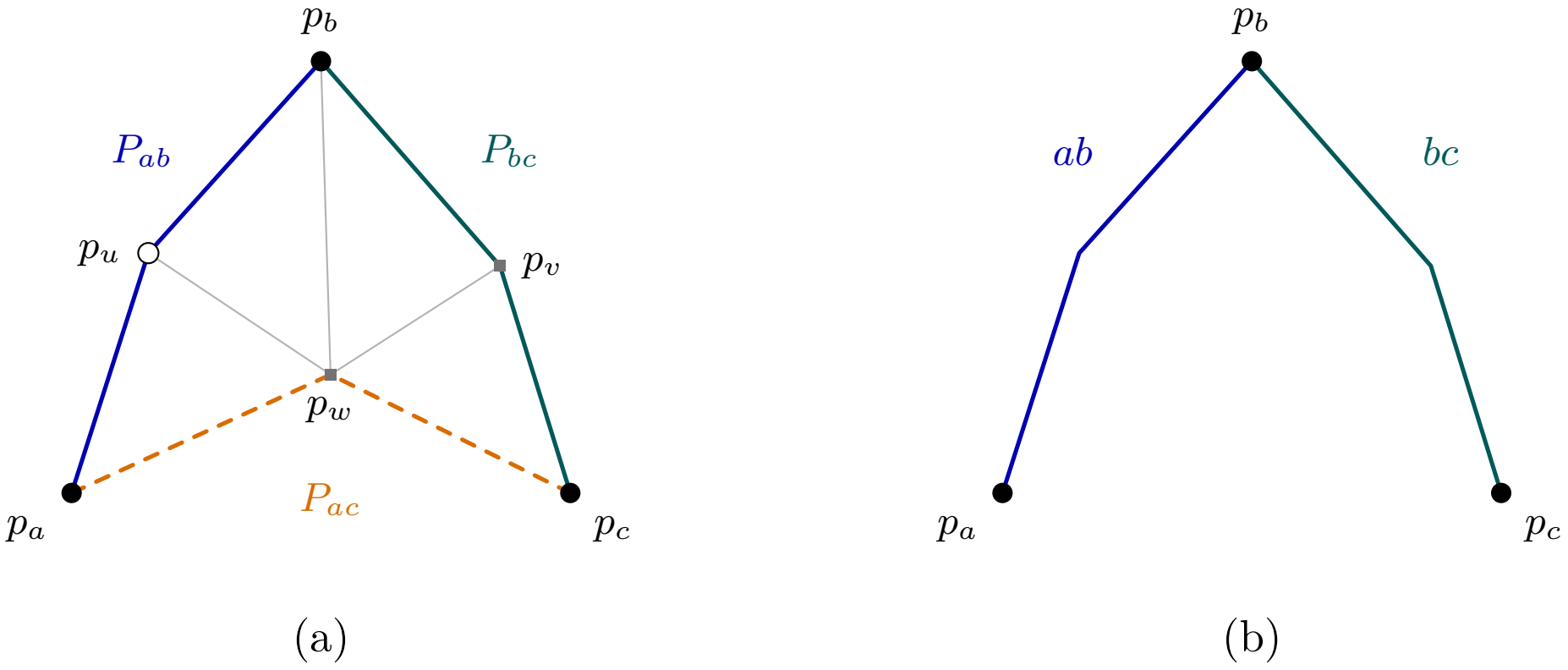
\begin{figure}[h!]
\centering
\newcommand{\frpoints}{
    \coordinate (a) at (-.78,-.45);
    \coordinate (b) at (0,.90);
    \coordinate (c) at (.78,-.45);
    \coordinate (u) at (-.54,.30);
    \coordinate (v) at (.56,.26);
    \coordinate (w) at (.03,-.08);
}
\tikzset{
    fr panel/.style={x=2.5cm,y=2.5cm,line cap=round,
        line join=round,every node/.style={font=\small}},
    fr sample/.style={circle,fill=black,inner sep=1.6pt},
    fr terminal/.style={circle,draw,fill=white,inner sep=1.6pt},
    fr other/.style={rectangle,fill=black!55,inner sep=1.3pt},
    fr ab/.style={blue!70!black,line width=.95pt},
    fr bc/.style={teal!70!black,line width=.95pt},
    fr ac/.style={orange!85!black,dashed,line width=.95pt}
}

\begin{minipage}[t]{.48\linewidth}
    \centering
    \begin{tikzpicture}[fr panel]
        \path[use as bounding box]
            (-1.08,-.72) rectangle (1.08,1.12);
        \frpoints
        \draw[black!30] (b)--(w) (u)--(w) (v)--(w);
        \draw[fr ab] (a)--(u)--(b);
        \draw[fr bc] (b)--(v)--(c);
        \draw[fr ac] (a)--(w)--(c);
        \node[fr sample,label=below left:$p_a$] at (a) {};
        \node[fr sample,label=above:$p_b$] at (b) {};
        \node[fr sample,label=below right:$p_c$] at (c) {};
        \node[fr terminal,label=left:$p_u$] at (u) {};
        \node[fr other,label=right:$p_v$] at (v) {};
        \node[fr other,label=below:$p_w$] at (w) {};
        \node[blue!70!black] at (-.56,.62) {$P_{ab}$};
        \node[teal!70!black] at (.59,.62) {$P_{bc}$};
        \node[orange!85!black] at (.03,-.47) {$P_{ac}$};
    \end{tikzpicture}
    \par\smallskip (a)
\end{minipage}\hfill
\begin{minipage}[t]{.48\linewidth}
    \centering
    \begin{tikzpicture}[fr panel]
        \path[use as bounding box]
            (-1.08,-.72) rectangle (1.08,1.12);
        \frpoints
        \draw[fr ab] (a)--(u)--(b);
        \draw[fr bc] (b)--(v)--(c);
        \node[fr sample,label=below left:$p_a$] at (a) {};
        \node[fr sample,label=above:$p_b$] at (b) {};
        \node[fr sample,label=below right:$p_c$] at (c) {};
        \node[blue!70!black] at (-.56,.62) {$ab$};
        \node[teal!70!black] at (.59,.62) {$bc$};
    \end{tikzpicture}
    \par\smallskip (b)
\end{minipage}

\caption{(a) The three fixed paths for $r=1$, $T=\{a,b,c,u\}$,
and $R=\{a,b,c\}$. Filled circles mark vertices of $R$, the
hollow circle marks $u\in T\setminus R$, and squares mark
vertices outside $T$. The middle vertices of $P_{ab}$ and
$P_{bc}$ are $u$ and $v$, with $A_{ab}\cap R=\{a,b\}$ and
$A_{bc}\cap R=\{b,c\}$. The middle vertex $w$ of $P_{ac}$
is adjacent to all three vertices of $R$, so $A_{ac}\cap R=R$.
(b) The graph $F_R$, with edges $ab$ and $bc$ drawn along
$\gamma(P_{ab})$ and $\gamma(P_{bc})$, respectively.}
\label{fig:empty-pair-graph}
\end{figure}

For $R\subseteq T$, let $F_R$ be the graph on vertex set $R$, defined as follows for distinct $a,b\in R$:
$$
    ab\in E(F_R)
    \quad\Longleftrightarrow\quad
    A_{ab}\cap R=\{a,b\}.
    \refstepcounter{equation}\label{eq:even-empty-pairs}
  \eqno(\theequation)
$$
Now, draw the graph $F_R$ like following: Place each vertex $a\in R$ at its representing point $p_a$. To draw the edge $ab\in E(F_R)$, use the polygonal trace
$\gamma(P_{ab})$ to connect $p_a$ to $p_b$. This trace follows the segments $p_up_v$ for consecutive vertices $u,v$ along the fixed path $P_{ab}$ from $a$ to $b$. See Figure \ref{fig:empty-pair-graph}, for better understanding. 

In the proof of the next lemma, we use the following theorem:

\begin{theorem}[Strong Hanani--Tutte theorem~\cite{FKP2017}]\label{thm:Hanani-Tutte}
If a graph admits a drawing in the plane in which every pair of independent edges (edges without a common endpoint) crosses an even number of times, then the graph is planar.
\end{theorem}

\begin{lemma}
\label{lem:planarity-criterion}
The graph $F_R$ defined by~\eqref{eq:even-empty-pairs} is planar for every $R\subseteq T$ if the following condition holds:

If $\gamma(P_{ab})$ and $\gamma(P_{ce})$ intersect
    for four distinct vertices $a,b,c,e\in T$, then
    $$
        \{a,b\}\cap A_{ce}\ne\varnothing
        \qquad\text{or}\qquad
        \{c,e\}\cap A_{ab}\ne\varnothing.
    $$
\end{lemma}

\begin{proof}
Let $ab$ and $ce$ be two independent edges of $F_R$.
By the definition of $F_R$ in~\eqref{eq:even-empty-pairs},
we have
$$
    A_{ab}\cap R=\{a,b\}
    \qquad\text{and}\qquad
    A_{ce}\cap R=\{c,e\}.
$$
Since $a,b,c,e$ are four distinct vertices of $R$, it follows that
$$
    \{c,e\}\cap A_{ab}=\varnothing
    \qquad\text{and}\qquad
    \{a,b\}\cap A_{ce}=\varnothing.
$$
Hence, by the hypothesis of the lemma, the traces $\gamma(P_{ab})$ and $\gamma(P_{ce})$ can not intersect. Thus, the traces corresponding to any two independent edges of $F_R$ are disjoint.

Hence, in the drawing of $F_R$ which we defined above, any two independent edges of $F_R$ don't cross. So, $F_R$ admits a drawing in which every pair of independent edges crosses zero times, which is even. By the strong Hanani--Tutte theorem (Theorem~\ref{thm:Hanani-Tutte}), $F_R$ is planar.
\end{proof}

\begin{lemma}
\label{lem:even-planarity}
For every $R\subseteq T$, the graph $F_R$ is planar.
\end{lemma}

\begin{proof}
We verify the intersection condition in
Lemma~\ref{lem:planarity-criterion}. Let $a,b,c,e$ be four distinct vertices such that $\gamma(P_{ab})$ and $\gamma(P_{ce})$ intersect. We call these vertices $\{a,b,c,e\}$ terminals. Recall the middle vertices of $P_{ab}$ and $P_{ce}$ are $m_{ab}$ and $m_{ce}$, respectively.

Each path consists of two arms, one from each terminal to its middle vertex. Hence the trace of an arm of $P_{ab}$ meets the trace of an arm of $P_{ce}$. Without loss of generality, we may assume that these arms
run from $a$ to $m_{ab}$ and from $c$ to $m_{ce}$, as in Figure~\ref{fig:even-planarity}. Both arms have at most $r$
edges. Applying Lemma~\ref{lem:even-switch} gives
$$
    \operatorname{dist}_G(a,m_{ce})\le r
    \qquad\text{or}\qquad
    \operatorname{dist}_G(c,m_{ab})\le r.
$$

\begin{figure}[!htbp]
\centering
\begin{tikzpicture}[
    x=1cm,y=1cm,
    line cap=round,line join=round,
    terminal/.style={circle,fill=black,inner sep=1.5pt},
    middle/.style={circle,draw=black,fill=white,inner sep=2pt},
    every node/.style={font=\small}
]
    \coordinate (a) at (-3,1);
    \coordinate (c) at (-3,-1);
    \coordinate (mab) at (.8,-.9);
    \coordinate (mce) at (.8,.9);
    \coordinate (b) at (3,-1.7);
    \coordinate (e) at (3,1.7);
    \coordinate (q) at (-1,0);

    \draw[blue!70!black,line width=1.1pt]
        (a)--node[pos=.22,above,sloped] {$\le r$ edges} (mab)--(b);
    \draw[orange!80!black,line width=1.1pt]
        (c)--node[pos=.22,below,sloped] {$\le r$ edges} (mce)--(e);

    \node[terminal,label=left:$p_a$] at (a) {};
    \node[terminal,label=left:$p_c$] at (c) {};
    \node[middle,label=below:$p_{m_{ab}}$] at (mab) {};
    \node[middle,label=above:$p_{m_{ce}}$] at (mce) {};
    \node[terminal,label=right:$p_b$] at (b) {};
    \node[terminal,label=right:$p_e$] at (e) {};
    \node[above=2pt] at (q) {$q$};
    \node[text=blue!70!black] at (2,-.7) {$\gamma(P_{ab})$};
    \node[text=orange!80!black] at (2,.7) {$\gamma(P_{ce})$};
\end{tikzpicture}
\caption{The traces of the $a$--$m_{ab}$ and $c$--$m_{ce}$
arms meet at $q$, which may lie in the interior of an edge
segment.}
\label{fig:even-planarity}
\end{figure}
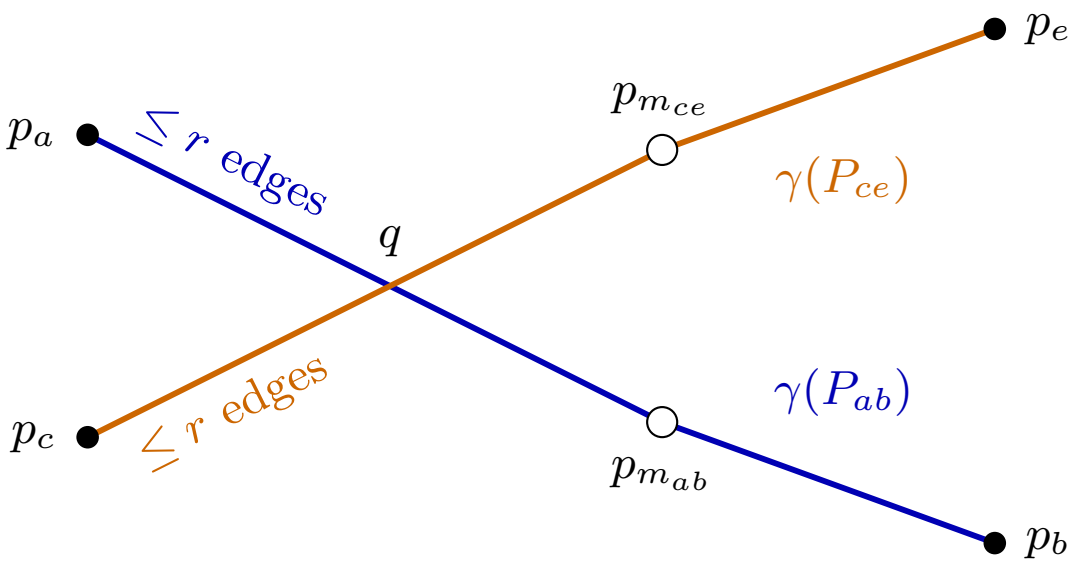
Since $A_{ce}=B_G(m_{ce},r)$ and $A_{ab}=B_G(m_{ab},r)$,
we obtain $a\in A_{ce}$ or $c\in A_{ab}$. Hence by Lemma \ref{lem:planarity-criterion}, $F_R$ is planar.
\end{proof}

The next lemma proves the approximation factor. 

\begin{lemma}[Eleven-terminal sampling]
\label{lem:eleven-terminal-sampling}
Let $T$ be a finite set with $|T|\ge2$. For each unordered pair $\{a,b\}\subseteq T$, fix a candidate $A_{ab}$ containing $a,b$.
Suppose for every $R\subseteq T$, the graph $F_R$ defined by~\eqref{eq:even-empty-pairs} is planar. Then
$$
    \max_{\{a,b\}\subseteq T}|A_{ab}\cap T|
    \ge \frac{5|T|}{66}.
$$
\end{lemma}

\begin{proof}
Let $N=|T|$ and $M=\max_{\{a,b\}\subseteq T}|A_{ab}\cap T|$. For every pair $\{a,b\}\subseteq T$, $A_{ab}$ contains $\{a,b\}$, so $M\ge2$. This proves the lemma when $N\le26$.

Now assume $N\ge27$ and for the sake of contradiction,  $M<5N/66$. Choose an $11$-element subset $R$ of $T$ uniformly at random. Planarity of $F_R$ gives

$$
    \mathbb{E}[|E(F_R)|]\le 3\cdot11-6=27.
    \refstepcounter{equation}\label{eq:even-planar-upper}  
\eqno(\theequation)
$$

Fix an unordered pair $\{a,b\}\subseteq T$, and define $s=|A_{ab}\cap T|$. Since $a,b\in A_{ab}$, exactly $s-2$
other vertices of $T$ lie in $A_{ab}$. For $ab$ to be an edge of $F_R$, the sample $R$ must contain $a,b$ and avoid these $s-2$ other vertices.

Conditioned on $a,b\in R$, the remaining nine sampled vertices form a uniformly random $9$-element subset of $T\setminus\{a,b\}$. There are $\binom{N-2}{9}$ possible choices. Conditioned on $a,b\in R$, the edge $ab$ is present in $F_R$ if and only if all nine vertices belong to $T\setminus A_{ab}$, which has $N-s$ elements. Hence,

$$
    \Pr\bigl[ab\in E(F_R)\mid a,b\in R\bigr]
    =\frac{\binom{N-s}{9}}{\binom{N-2}{9}}
    =\prod_{j=0}^{8}\frac{N-s-j}{N-2-j}
    =\prod_{j=0}^{8}
       \left(1-\frac{s-2}{N-2-j}\right).
\refstepcounter{equation}\label{eq:multiply}  
\eqno(\theequation)
$$

Now, since $s\le M<5N/66$,
$$
    s-2
    <\frac{5N}{66}-2
    <\frac{5(N-10)}{66} \implies \frac{s-2}{N-10}<5/66.
$$
For each $j\in\{0,\ldots,8\}$, we have
$N-2-j\ge N-10>0$. Therefore,
$$
    0\le
    \frac{s-2}{N-2-j}
    \le
    \frac{s-2}{N-10}
    <\frac{5}{66}.
$$
Thus every factor in the product \eqref{eq:multiply} is strictly greater than
$1-5/66=61/66$, giving
$$
    \Pr\bigl[ab\in E(F_R)\mid a,b\in R\bigr]
    >\left(\frac{61}{66}\right)^9.
$$

To obtain the probability that $ab\in E(F_R)$, we must also account for the probability that both endpoints are sampled. Among the $\binom{N}{11}$ possible samples,
exactly $\binom{N-2}{9}$ contain both $a$ and $b$. Hence,
$$
    \Pr[a,b\in R]
    =\frac{\binom{N-2}{9}}{\binom{N}{11}}
    =\frac{11\cdot10}{N(N-1)}
    =\frac{55}{\binom{N}{2}}.
    \refstepcounter{equation}\label{eq:multiply_1}  
\eqno(\theequation)
$$
Combining the lower bound on the conditional probability and \eqref{eq:multiply_1}, we obtain
$$
    \Pr\bigl[ab\in E(F_R)\bigr]
    >\frac{55}{\binom{N}{2}}
      \left(\frac{61}{66}\right)^9.
$$

By linearity of expectation,
$$
    \mathbb{E}[|E(F_R)|]
    =\sum_{\{a,b\}\subseteq T}
      \Pr\bigl[ab\in E(F_R)\bigr]
    >\binom{N}{2}\,
      \frac{55}{\binom{N}{2}}
      \left(\frac{61}{66}\right)^9
    =55\left(\frac{61}{66}\right)^9
      >27.
$$

This contradicts \eqref{eq:even-planar-upper}. Hence, $M\geq 5N/66$.
\end{proof}

\begin{remark}\label{remark:even_to_odd}
Note that the proof of Lemma~\ref{lem:eleven-terminal-sampling} does not depend on whether $d$ is even or odd. For any $d$-clique $T$ with $|T|\ge 2$, the lemma applies whenever each candidate $A_{ab}$ contains $\{a,b\}$ and the resulting graph $F_R$ is planar for every $R\subseteq T$. For odd $d$, we will construct suitable candidates satisfying these conditions and use the lemma to obtain the same $13.2$-approximation ratio in Section \ref{sec:odd-represented}.
\end{remark}

\begin{theorem}
\label{thm:even-largest-ball}
For even $d$ (i.e. $d=2r$) and any $d$-clique $T$, with $|T|\ge 2$, the following holds:
$$
    \max_{v\in V(G)}|B_G(v,r)\cap T|
    \ge \frac{5}{66}|T|.
$$
Hence, returning a largest radius-$r$ graph ball gives a deterministic $66/5=13.2$ approximation for \dc, when $d$ is even.
\end{theorem}

\begin{proof}
The proof follows directly from Lemmas \ref{lem:even-planarity} and \ref{lem:eleven-terminal-sampling}.
\end{proof}

\subsection{Odd distance bounds}
\label{subsec:largest-ball-all-distances}

For odd $d=2r+1$, let $T$ be a $d$-clique with $|T|\ge 2$. Since $T$ is also a $(2r+2)$-clique, Theorem~\ref{thm:even-largest-ball} guarantees a
radius-$(r+1)$ ball containing at least $5|T|/66$ vertices of $T$. So we have a satisfactory $(r+1)$ radius ball, to get a $r$ radius ball from it we use the following covering lemma.

\begin{theorem}[Theorem 2 of \cite{BatemanErdos1951}]\label{th:erdos}
    It is impossible to have $20$ points in a closed disk of radius $2$ such that one of the points is at the center and all of their mutual distances are at least $1$. 
\end{theorem}

In graph-theoretic terms, Theorem~\ref{th:erdos} implies that in a unit disk graph, every independent set $I$ in $G[B_G(v,2)]$ containing $v$ has at most $19$ vertices. Indeed, the representing vertex points of the vertices in $I$ lie in the Euclidean disk of radius two centered at $p_v$ and are pairwise more than one unit apart. The following lemma uses this fact to find a big enough $r$-ball. 

\begin{lemma}
\label{lem:twenty-five-ball-cover}
For every vertex $u$ of a unit disk graph and every integer
$r\ge1$, there is a set $I$ of at most $19$ vertices such that
$$
    B_G(u,r+1)\subseteq\bigcup_{i\in I}B_G(i,r).
$$
\end{lemma}

\begin{proof}
Choose a maximal independent set $I$ in $G[B_G(u,2)]$ containing $u$. By Theorem \ref{th:erdos}, $|I|\le19$.

Since $u\in I$, the balls centered at $I$ already cover $B_G(u,r)$, hence let $z\in B_G(u,r+1)\setminus B_G(u,r)$. Let $u=u_0,u_1,\ldots,u_{r+1}=z$ be a shortest path from $u$ to $z$. Note that $u_2\in B_G(u,2)$ and $\operatorname{dist}_G(u_2,z)=r-1$. 

By maximality of $I$, some $x\in I$ satisfies
$\operatorname{dist}_G(x,u_2)\le1$. Thus
$$
    \operatorname{dist}_G(x,z)\le\operatorname{dist}_G(x,u_2)+\operatorname{dist}_G(u_2,z)\le1+(r-1)=r.
$$
Hence, $z\in B_G(x,r)$. This closes the proof of the lemma.
\end{proof}

Hence, we conclude with the final theorem.

\begin{theorem}
\label{thm:largest-ball-all-distances}
Let $G$ be a connected nonempty unit disk graph, and $d\ge2$ be an integer. Define $r=\lfloor d/2\rfloor$ and let $S$ be a largest ball $B_G(v,r)$ of radius $r$ in $G$.
Then,
$$
    |S|\ge
    \begin{cases}
      \dfrac{5}{66}\operatorname{OPT}^{\mathrm{clq}}_d(G),
          & d\text{ even},\\[2mm]
      \dfrac{5}{1254}\operatorname{OPT}^{\mathrm{clq}}_d(G),
          & d\text{ odd}.
    \end{cases}
$$

\end{theorem}

\begin{proof}
The even case follows from Theorem~\ref{thm:even-largest-ball}.
Let $d=2r+1$ and consider a maximum $d$-clique $T$. Since $T$ is also a $2(r+1)$-clique, by Theorem \ref{thm:even-largest-ball} there exists a vertex $u$ such that
$$
    |B_G(u,r+1)\cap T|\ge\frac{5}{66}|T|.
$$
By Lemma~\ref{lem:twenty-five-ball-cover}, at most $19$ radius-$r$ balls cover $B_G(u,r+1)$. One of these balls
$B_G(i,r)$ therefore satisfies
$$
    |B_G(i,r)\cap T|
       \ge \frac{1}{19}|B_G(u,r+1)\cap T|
       \ge \frac{5}{66\cdot19}|T|
       =\frac{5|T|}{1254}.
$$
Every radius-$r$ ball is a $d$-clique in $G$. The largest radius-$r$ ball has at least this many vertices, giving approximation factor $250.8$.
\end{proof}

Computing a largest ball of radius $\lfloor d/2\rfloor$ by one breadth-first search per vertex, stopped at depth $r$, takes $O(n(n+m))$ time, where $n$ (resp. $m$) is the number of vertices (resp. edges) in $G$. The algorithm uses only adjacency lists (the unit disk representation of $G$ is not needed). The unit disk representation is used only in the analysis.

\section{Reducing the approximation factor to \texorpdfstring{$13.2$}{13.2} for odd \texorpdfstring{$d$}{d}}
\label{sec:odd-represented}

Let $G=(V,E)$ be a unit disk graph and let $d=2r+1$, where $r\ge1$ is an integer. We use the notations defined in the previous section for the unit disk representation. Additionally, for an edge $xy\in E$, let $D_{xy}$ be the closed disk centered at the midpoint of the segment $p_xp_y$ with radius $\tfrac12\|p_x-p_y\|$, and define
$$
    K_{xy}=\{z\in V:p_z\in D_{xy}\}.
$$
Since $xy\in E$, the diameter of $D_{xy}$ is at most one.
Hence $K_{xy}$ is a clique containing $x$ and $y$. 

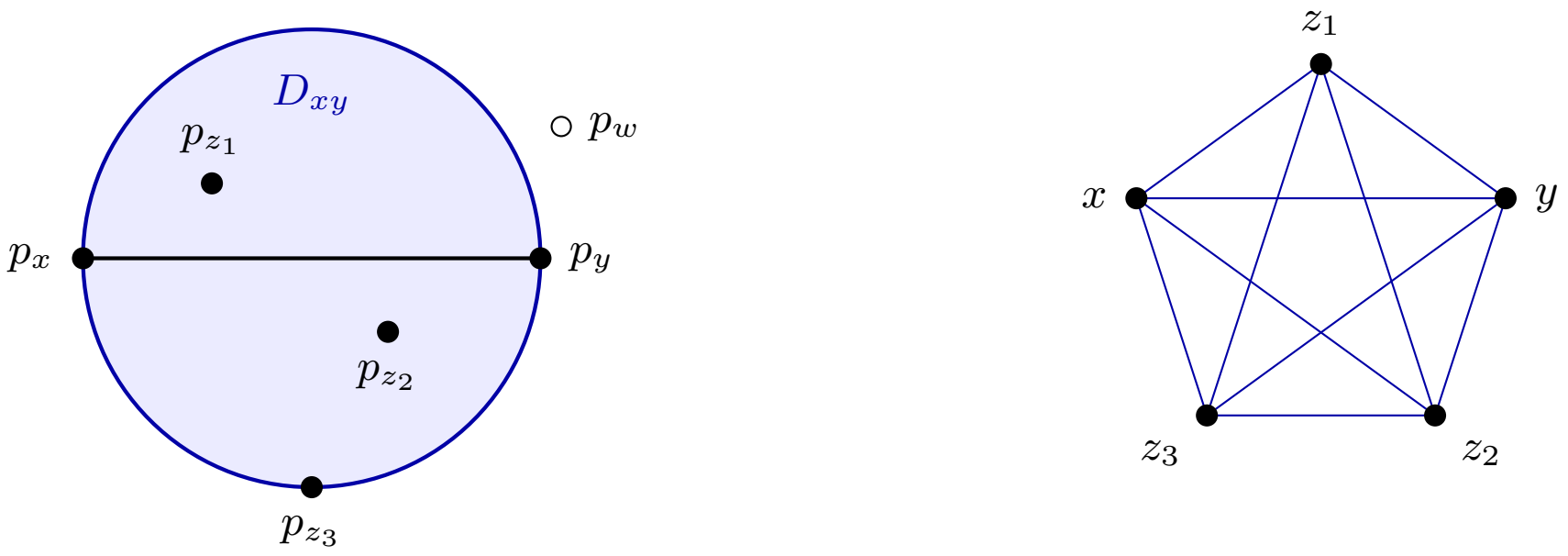
\begin{figure}[!htbp]
\centering
\tikzset{
    included/.style={circle, fill=black, inner sep=1.6pt},
    excluded/.style={circle, draw=black, fill=white, inner sep=1.4pt}
}

\begin{minipage}[t]{0.48\linewidth}
\centering
\begin{tikzpicture}[every node/.style={font=\small}]
    \path[use as bounding box] (-2.3,-2.2) rectangle (2.4,1.9);

    \coordinate (x) at (-1.65,0);
    \coordinate (y) at ( 1.65,0);

    \filldraw[fill=blue!8, draw=blue!65!black, thick]
        (0,0) circle[radius=1.65cm];
    \node[text=blue!65!black] at (0,1.18) {$D_{xy}$};
    \draw[thick] (x) -- (y);

    \node[included, label=left:$p_x$] at (x) {};
    \node[included, label=right:$p_y$] at (y) {};
    \node[included, label=above:$p_{z_1}$] at (-0.72,0.54) {};
    \node[included, label=below:$p_{z_2}$] at (0.55,-0.53) {};
    \node[included, label=below:$p_{z_3}$] at (0,-1.65) {};
    \node[excluded, label=right:$p_w$] at (1.80,0.95) {};
\end{tikzpicture}
\par\smallskip
{\small (a) The closed disk $D_{xy}$.}
\end{minipage}\hfill
\begin{minipage}[t]{0.48\linewidth}
\centering
\begin{tikzpicture}[every node/.style={font=\small}]
    \path[use as bounding box] (-2.3,-2.2) rectangle (2.4,1.9);

    \coordinate (x)  at (162:1.4);
    \coordinate (y)  at (18:1.4);
    \coordinate (z1) at (90:1.4);
    \coordinate (z2) at (-54:1.4);
    \coordinate (z3) at (-126:1.4);

    \foreach \a/\b in {x/y,x/z1,x/z2,x/z3,y/z1,y/z2,y/z3,
                       z1/z2,z1/z3,z2/z3}
        \draw[blue!65!black] (\a) -- (\b);

    \node[included, label=left:$x$] at (x) {};
    \node[included, label=right:$y$] at (y) {};
    \node[included, label=above:$z_1$] at (z1) {};
    \node[included, label=below right:$z_2$] at (z2) {};
    \node[included, label=below left:$z_3$] at (z3) {};
\end{tikzpicture}
\par\smallskip
{\small (b) The induced clique $G[K_{xy}]$.}
\end{minipage}

\caption{The filled points in (a) represent the vertices of
$K_{xy}=\{x,y,z_1,z_2,z_3\}$. The boundary point $p_{z_3}$
belongs to $D_{xy}$. Any two points in $D_{xy}$ are at distance
at most $\|p_x-p_y\|\le 1$, so the corresponding vertices are
adjacent in $G$, as shown in (b).}
\label{fig:diameter-disk}
\end{figure}

Define
$B_G(K,r)=\bigcup_{v\in K}B_G(v,r)$ for the radius-$r$ expansion of a set $K$. Note that $B_G(K_{xy},r)$ has induced diameter at most $2r+1$. Indeed, for any two vertices in $B_G(K_{xy},r)$, their shortest paths to $K_{xy}$ have length at most $r$ each and stay inside $B_G(K_{xy},r)$. Since $K_{xy}$ is a clique, the endpoints of these paths in $K_{xy}$ are equal or adjacent. We show that one of the expansions $B_G(K_{xy},r)$ or ordinary radius-$r$ balls is a $13.2$-approximate solution to the \dc, even when $d$ is odd.

Let $T$ be a nonempty $(2r+1)$-clique in $G$, with $|T|\ge 2$. For each unordered pair $\{a,b\}\subseteq T$, fix a shortest path $P_{ab}$ in graph $G$. If it has even length, let $m_{ab}$ be its middle vertex and define $A_{ab}=B_G(m_{ab},r)$.
If it has odd length, let $xy$ be its central edge, with $x$ closer to $a$ along the path, and define $A_{ab}=B_G(K_{xy},r)$. 

If length of $P_{ab}$ is even, the two arms run from $a$ and $b$ to $m_{ab}$. Otherwise, they run from $a$ to $x$ and from $b$ to $y$; the edge $xy$ is called the central edge. Each arm has at most $r$ edges. Therefore,
$$
    \{a,b\}\subseteq V(P_{ab})\subseteq A_{ab}.
    \label{eq:odd-path-containment}
$$

 Define $F_R$ by~\eqref{eq:even-empty-pairs} using the candidates $A_{ab}$ above.

\begin{lemma}
\label{lem:odd-planarity}
For every $R\subseteq T$, the graph $F_R$ is planar.
\end{lemma}

\begin{proof}
By Lemma~\ref{lem:planarity-criterion}, it suffices to show that if $\gamma(P_{ab})$ and $\gamma(P_{ce})$ intersect for four distinct vertices $\{a,b,c,e\}\subseteq T$, then $\{a,b\}\cap A_{ce}\neq \emptyset$ or
 $\{c,e\}\cap A_{ab}\neq \emptyset$. We call $a,b,c,e$ as terminals.

Suppose the traces of two arms, one from $P_{ab}$ and the other from $P_{ce}$, intersect. Without loss of generality,
let these arms run from $a$ to $u$ and from $c$ to $v$,
respectively. By the construction of the candidates, we have $B_G(u,r)\subseteq A_{ab}$ and $B_G(v,r)\subseteq A_{ce}$.

Since both arms have length at most $r$ and their traces intersect, Lemma~\ref{lem:even-switch} gives
$$
    \operatorname{dist}_G(a,v)\le r
    \qquad\text{or}\qquad
    \operatorname{dist}_G(c,u)\le r.
$$
Therefore, $a\in B_G(v,r)\subseteq A_{ce}$ or
$c\in B_G(u,r)\subseteq A_{ab}$, as required.

Otherwise, the intersection involves a central edge. For any point $q$ on the segment $p_xp_y$, define
$$
    h_{xy}(q)=\min\{\|q-p_x\|,\|q-p_y\|\}.
$$
Note that the closed disk of radius $h_{xy}(q)$ with the center $q$ lies inside $D_{xy}$. Indeed, if $o$ is the midpoint of $p_xp_y$, then $h_{xy}(q)=\tfrac12\|p_x-p_y\|-\|q-o\|$, and the containment follows from the triangle inequality. See Figure \ref{fig:central-edge-disk-containment} for clarity.

\begin{figure}[!htbp]
\centering
\begin{tikzpicture}[every node/.style={font=\small}]
    \coordinate (x) at (-2.1,0);
    \coordinate (y) at ( 2.1,0);
    \coordinate (q) at (-0.65,0);

    \filldraw[fill=blue!8, draw=blue!65!black, thick]
        (0,0) circle[radius=2.1cm];
    \node[text=blue!65!black] at (1.15,1.28) {$D_{xy}$};

    \filldraw[fill=orange!18, draw=orange!80!black, thick]
        (q) circle[radius=1.45cm];

    \draw[thick] (x) -- (y);
    \draw[orange!80!black, very thick]
        (x) -- node[midway, below=3pt] {$h_{xy}(q)$} (q);

    \fill (x) circle[radius=1.6pt] node[left] {$p_x$};
    \fill (y) circle[radius=1.6pt] node[right] {$p_y$};
    \fill (q) circle[radius=1.6pt] node[above] {$q$};
\end{tikzpicture}
\caption{Here $p_x$ is the nearer endpoint to $q$, so
$h_{xy}(q)=\|q-p_x\|$. The orange disk is centered at $q$
with radius $h_{xy}(q)$. It lies inside $D_{xy}$.}
\label{fig:central-edge-disk-containment}
\end{figure}
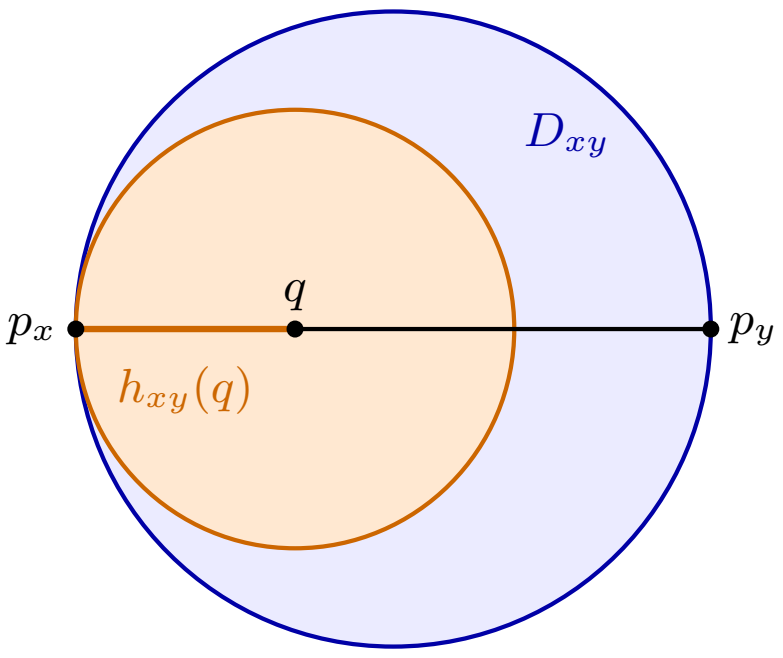

 Without loss of generality, let the trace of arm edge $uv$ of $P_{ab}$ meets the trace of the central edge $xy$ of $P_{ce}$ at $q$. By relabeling, we may assume that the arm runs from $a$ to $v$ (through $u$), and that $p_x$ is a nearest endpoint of $p_xp_y$ to $q$. The prefix from $a$ to $u$ has length at most $r-1$. See Figure \ref{fig:arm-central-intersection} for better understanding.

\begin{figure}[h!]
\centering
\begin{tikzpicture}[
    every node/.style={font=\small},
    arm/.style={orange!80!black, thick},
    central/.style={blue!65!black, thick}
]
    \coordinate (x) at (-2.10,0);
    \coordinate (y) at ( 2.10,0);
    \coordinate (q) at (-0.65,0);
    \coordinate (u) at (-1.35, 1.40);
    \coordinate (v) at (-0.05,-1.20);
    \coordinate (a) at (-2.70, 1.90);
    \coordinate (c) at (-3.15,-0.60);
    \coordinate (e) at ( 3.20, 0.50);

    \draw[central, dashed] (c) -- (x) (y) -- (e);
    \draw[central] (x) -- (y);

    \draw[arm, dashed] (a) -- (u) (v) -- (0.65,-1.65);
    \draw[arm, ->, >=stealth] (u) -- (v);

    \draw[gray, thin] (x) -- (-2.10,-0.40);
    \draw[gray, thin] (q) -- (-0.65,-0.40);
    \draw[blue!65!black, thin, <->]
        (-2.10,-0.40) -- node[midway, below] {$h_{xy}(q)$}
        (-0.65,-0.40);

    \fill (a) circle[radius=1.6pt] node[left] {$p_a$};
    \fill (u) circle[radius=1.6pt] node[above] {$p_u$};
    \fill (v) circle[radius=1.6pt] node[below left] {$p_v$};
    \fill (c) circle[radius=1.6pt] node[left] {$p_c$};
    \fill (x) circle[radius=1.6pt] node[above left] {$p_x$};
    \fill (y) circle[radius=1.6pt] node[below right] {$p_y$};
    \fill (e) circle[radius=1.6pt] node[right] {$p_e$};
    \fill (q) circle[radius=1.6pt] node[above right] {$q$};
\end{tikzpicture}
\caption{The arm of $P_{ab}$ starting at $a$ encounters $u$ before $v$.
The segment $p_up_v$ meets the central edge segment $p_xp_y$ of $P_{ce}$ at
$q$. In the configuration shown, $p_x$ is closer to $q$ than $p_y$, so
$h_{xy}(q)=\|q-p_x\|$. Dashed lines represent subpaths.}
\label{fig:arm-central-intersection}
\end{figure}
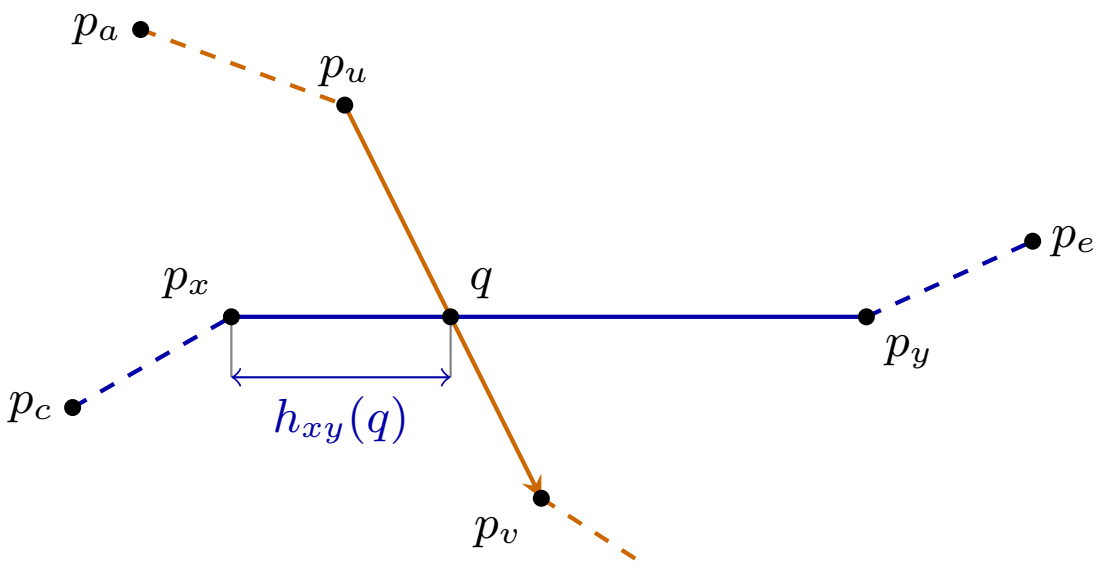

If $u=x$ or $ux\in E$, this gives a walk of length at most $r$ from $a$ to $x\in K_{xy}$. Hence $a\in B_G(K_{xy},r)=A_{ce}$. 

Otherwise,
$$
    1<\|p_u-p_x\|
       \le \|p_u-q\|+h_{xy}(q).
$$
Since $q$ lies on $p_up_v$ and $\|p_u-p_v\|\le1$, it follows
that
$$
    \|p_v-q\|=\|p_u-p_v\|-\|p_u-q\|< \|p_u-p_v\|+h_{xy}(q)-1\le h_{xy}(q).
$$
Therefore $p_v\in D_{xy}$, so $v\in K_{xy}$. Since $\operatorname{dist}_G(a,v)\leq r$, we obtain $a\in B_G(K_{xy},r)=A_{ce}$. Thus $a\in A_{ce}$ in both cases.

Finally, suppose the traces of two central edges meet at $q$. Let the central edge of $P_{ab}$ be $x'y'$ and that of $P_{ce}$ be $xy$. Without loss of generality, relabel the endpoints and swap the roles of the two paths if necessary so that $p_x$ and $p_{x'}$ are the closest endpoints to $q$ on their respective central edges, and $\|p_x-q\|\leq \|p_{x'}-q\|$. By the disk containment, $p_x$ lies in $D_{x'y'}$, so $x\in K_{x'y'}$. Relabel $c,e$ if necessary so that the arm from $c$ ends at $x$. But $\operatorname{dist}_G(c,x)\leq r$, hence $c\in A_{ab}$. See Figure \ref{fig:central-central-intersection}, for better clarity.

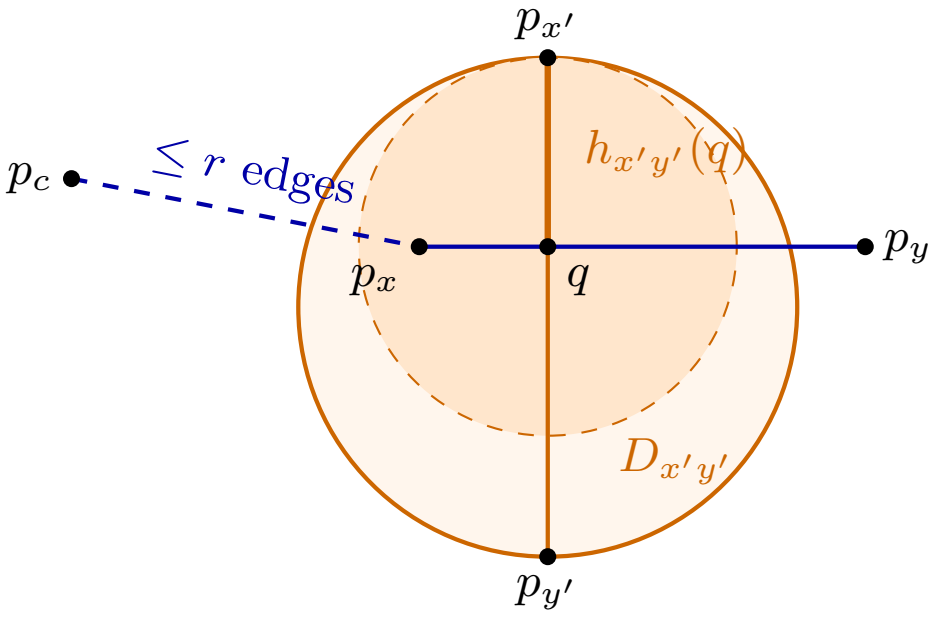
\begin{figure}[!htbp]
\centering
\begin{tikzpicture}[
    every node/.style={font=\small},
    ab/.style={orange!80!black, thick},
    ce/.style={blue!65!black, thick}
]
    \coordinate (q)  at (0,0);
    \coordinate (x)  at (-0.85,0);
    \coordinate (y)  at (2.10,0);
    \coordinate (xp) at (0,1.25);
    \coordinate (yp) at (0,-2.05);
    \coordinate (c)  at (-3.15,0.45);

    \filldraw[fill=orange!7, draw=orange!80!black, thick]
        (0,-0.40) circle[radius=1.65cm];
    \filldraw[fill=orange!20, draw=orange!80!black, dashed]
        (q) circle[radius=1.25cm];
    \node[text=orange!80!black] at (0.85,-1.42) {$D_{x'y'}$};

    \draw[ab] (xp) -- (yp);
    \draw[ce] (x) -- (y);
    \draw[ce, dashed]
        (c) -- node[midway, above, sloped] {$\le r$ edges} (x);

    \draw[ab, very thick]
        (q) -- node[midway, right=3pt] {$h_{x'y'}(q)$} (xp);

    \fill (c)  circle[radius=1.6pt] node[left] {$p_c$};
    \fill (x)  circle[radius=1.6pt] node[below left] {$p_x$};
    \fill (y)  circle[radius=1.6pt] node[right] {$p_y$};
    \fill (xp) circle[radius=1.6pt] node[above] {$p_{x'}$};
    \fill (yp) circle[radius=1.6pt] node[below] {$p_{y'}$};
    \fill (q)  circle[radius=1.6pt] node[below right] {$q$};
\end{tikzpicture}
\caption{The central segments $p_xp_y$ and $p_{x'}p_{y'}$ meet at $q$.
Since $\|p_x-q\|\le h_{x'y'}(q)=\|p_{x'}-q\|$, the point $p_x$ lies in
the dotted boundary darker disk centered at $q$, which is contained in $D_{x'y'}$.
Thus $x\in K_{x'y'}$, and the arm from $c$ to $x$ gives $c\in A_{ab}$.}
\label{fig:central-central-intersection}
\end{figure}
Hence, by Lemma \ref{lem:planarity-criterion}, we conclude the proof.
\end{proof}

\begin{theorem}
\label{thm:odd-represented-algorithm}
Let $G$ be a connected unit disk graph, and $d=2r+1$, where $r\ge1$. For every $d$-clique $T$ with $|T|\geq 2$, one of the candidates $A_{ab}$, for $\{a,b\}\subseteq T$, contains at least $5|T|/66$ vertices of $T$. Hence, there exists an edge $uv$ or vertex $x$, such that  
$$
    |B_G(K_{uv},r)|\ge \frac{5}{66}\operatorname{OPT}^{\mathrm{clq}}_d(G) \quad\text{or}\quad |B_G(x,r)|\ge \frac{5}{66}\operatorname{OPT}^{\mathrm{clq}}_d(G).
$$
\end{theorem}

\begin{proof}
Every candidate $A_{ab}$ contains its defining pair $\{a,b\}$,
and the preceding argument shows that $F_R$ is planar for every
$R\subseteq T$. As observed in the Remark \ref{remark:even_to_odd}, these are the only
conditions needed to apply the Lemma \ref{lem:eleven-terminal-sampling}. Thus, for some pair $\{a,b\}\subseteq T$, we have $|A_{ab}\cap T|\ge 5|T|/66$.

For the final assertion, take $T$ to be a maximum $d$-clique. If $|T|=1$, any radius-$r$ ball satisfies the stated bound and we are done. Otherwise, let $A_{ab}$ be the candidate given by Lemma \ref{lem:eleven-terminal-sampling}. If $A_{ab}=B_G(K_{uv},r)$ for a central edge $uv$, we have $|B_G(K_{uv},r)|\ge \frac{5}{66}\operatorname{OPT}^{\mathrm{clq}}_d(G)$. Otherwise, $A_{ab}=B_G(m_{ab},r)$. Hence $|B_G(x,r)|\ge \frac{5}{66}\operatorname{OPT}^{\mathrm{clq}}_d(G)$, for $x=m_{ab}$. This closes the proof.
\end{proof}

If we are given a unit disk representation of $G$, then it is straightforward to compute $K_{xy}$, for every edge $xy$. But it remains to show how to obtain the same approximation guarantee without access to the unit disk representation. Next we show that we do not need to recover the sets $K_{uv}$ themselves.

\subsection{Removing the unit disk representation}
\label{subsec:odd-without-representation}

Let $d=2r+1$ with $r\ge 1$. To replace
the candidates $B_G(K_{uv},r)$, we construct a family $\mathcal{K}_G$ of $(2r+1)$-cliques with the following property: For every nonempty clique $K$ of $G$, $\mathcal{K}_G$ contains a $(2r+1)$-clique of size at least $|B_G(K,r)|$. Since each $K_{uv}$ is a clique, computing such a family $\mathcal{K}_G$ suffices to preserve the approximation ratio. We include all ordinary radius-$r$ balls in $\mathcal{K}_G$ to cover the case of singleton cliques.

\subsubsection*{Co-bipartite neighborhood edge elimination orderings}
\label{subsec:cneeo}

A graph is \emph{co-bipartite} if its vertex set can be partitioned
into at most two cliques. Equivalently, its complement is bipartite.

Let $G=(V,E)$ be a graph. Consider a process in which the
edges of $G$ are removed one at a time, and let $F\subseteq E$
denote the set of remaining edges at any step. For an edge
$uv\in F$, define its \emph{current common neighborhood} as
$$
    N_F(u,v)=\{w\in V:uw\in F\text{ and }vw\in F\}.
$$
An edge $uv\in F$ is eligible for removal if the vertices
of $N_F(u,v)$ can be partitioned into at most two cliques
in the original graph $G$, i.e., if $G[N_F(u,v)]$ is
co-bipartite. Note that although the common neighborhood
is determined by the remaining edges, its co-bipartiteness
is checked with respect to the original graph $G$.

An ordering $e_1,\ldots,e_m$ of the edges of $G$ is called a
\emph{co-bipartite neighborhood edge elimination ordering}
if each edge is eligible for removal after all its preceding
edges in the ordering have been removed. More precisely,
for every $i\in\{1,\ldots,m\}$, letting $e_i=u_iv_i$ and
$F_i=\{e_i,\ldots,e_m\}$, the graph
$G[N_{F_i}(u_i,v_i)]$ is co-bipartite.

Given a graph that admits such an ordering, we can find one greedily.
Start with $F=E$. At each step, find an edge $uv\in F$ for which the
complement of $G[N_F(u,v)]$ is bipartite, append $uv$ to the ordering, and remove it from $F$. To see that the process cannot get stuck, fix any valid elimination ordering and consider its earliest edge that belongs to the current $F$. Its current common neighborhood is a subset of its common neighborhood when removed in the fixed ordering, and hence induces a co-bipartite graph. Thus at least one eligible edge exists whenever $F\neq\emptyset$. This greedy algorithm runs in polynomial time. Raghavan and Spinrad \cite{RS2003} showed that every unit disk graph admits such an ordering.

\begin{theorem}[\cite{RS2003}]
\label{thm:cneeo}
Every unit disk graph admits a co-bipartite neighborhood edge
elimination ordering.
\end{theorem}

\subsubsection*{Vertex set $X_i$ from the elimination ordering}
\label{subsec:elimination-sets}

Let $e_1,\ldots,e_m$ be a co-bipartite neighborhood edge elimination
ordering of $G$, where $e_i=u_iv_i$. Just before removing $e_i$, we
record its endpoints and their current common neighbors. Thus, for
$F_i=\{e_i,\ldots,e_m\}$, we define
$$
    X_i=\{u_i,v_i\}\cup N_{F_i}(u_i,v_i).
$$

By the property of the ordering, $N_{F_i}(u_i,v_i)$ can be partitioned
into two cliques in $G$, one of which may be empty. Since $u_i$ and
$v_i$ are adjacent to each other and to every current common
neighbor, we can add both endpoints to one part. Hence $G[X_i]$ is
co-bipartite. Moreover, any two vertices in $X_i$ are at distance
at most two in $G[X_i]$, since $u_i$ is adjacent to every other
vertex of $X_i$.

\begin{lemma}
\label{lem:clique-in-elimination-set}
Every clique $K$ in $G$ with at least two vertices is contained in some $X_i$.
\end{lemma}

\begin{proof}
Let $e_i=u_iv_i$ be the first edge of $K$ in the elimination ordering. Just before removing $e_i$, all edges of $K$ are still
present. Thus, for every $w\in K\setminus\{u_i,v_i\}$, both $u_iw$ and $v_iw$ belong to $F_i$. It follows that
$w\in N_{F_i}(u_i,v_i)$, and therefore $K\subseteq X_i$.
\end{proof}

In particular, Lemma~\ref{lem:clique-in-elimination-set} places each clique $K_{uv}$ inside some $X_i$.

\subsubsection*{Constructing a candidate from each $X_i$}
\label{subsec:odd-candidate-from-elimination-set}

Fix an index $i$ and let $A_i$ and $B_i$ be two cliques
that partition $X_i$. We construct a candidate $S_i$
from the radius-$r$ ball around $X_i$. To this end,
we partition $B_G(X_i,r)$ into two sets:
$W_i=B_G(X_i,r-1)$ and $L_i=B_G(X_i,r)\setminus W_i$.

We include every vertex of $W_i$ in $S_i$ and select a subset of $L_i$ using the following construction, ensuring that $S_i$ is a $(2r+1)$-clique.

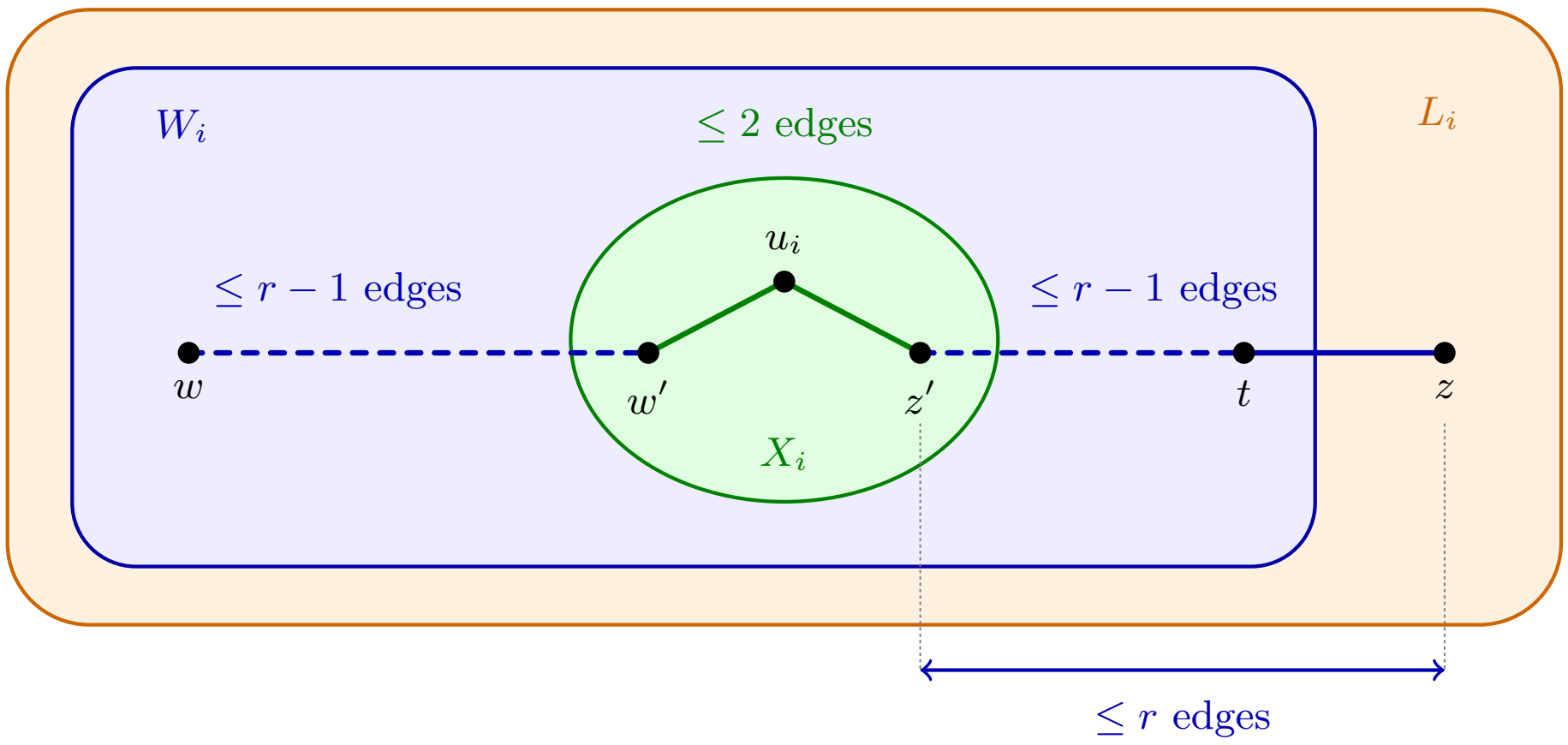
\begin{figure}[htbp]
\centering
\begin{tikzpicture}[
    every node/.style={font=\small},
    vertex/.style={circle,fill=black,inner sep=1.7pt},
    path/.style={blue!70!black,very thick},
    central/.style={green!50!black,very thick},
    line cap=round,
    line join=round
]

\filldraw[
    fill=orange!12,
    draw=orange!80!black,
    thick,
    rounded corners=18pt
] (-6,-2.1) rectangle (6,2.65);

\filldraw[
    fill=blue!7,
    draw=blue!65!black,
    thick,
    rounded corners=14pt
] (-5.5,-1.65) rectangle (4.1,2.2);

\filldraw[
    fill=green!12,
    draw=green!50!black,
    thick
] (0,0.1) ellipse (1.65cm and 1.25cm);

\node[orange!80!black] at (5.05,1.85) {$L_i$};
\node[blue!70!black] at (-4.65,1.75) {$W_i$};
\node[green!50!black] at (0,-0.78) {$X_i$};

\coordinate (w)  at (-4.6,0);
\coordinate (wp) at (-1.05,0);
\coordinate (ui) at (0,.55);
\coordinate (zp) at (1.05,0);
\coordinate (t)  at (3.55,0);
\coordinate (z)  at (5.1,0);

\draw[path,dashed] (w) -- (wp);

\draw[central] (wp) -- (ui) -- (zp);

\draw[path,dashed] (zp) -- (t);
\draw[path] (t) -- (z);

\node[vertex,label=below:$w$] at (w) {};
\node[vertex,label=below:$w'$] at (wp) {};
\node[vertex,label=above:$u_i$] at (ui) {};
\node[vertex,label=below:$z'$] at (zp) {};
\node[vertex,label=below:$t$] at (t) {};
\node[vertex,label=below:$z$] at (z) {};

\node[blue!70!black] at (-3.45,.48)
    {$\le r-1$ edges};

\node[green!50!black] at (0,1.75)
    {$\le 2$ edges};

\node[blue!70!black] at (2.85,.48)
    {$\le r-1$ edges};

\draw[gray,densely dotted]
    (1.05,-.55) -- (1.05,-2.45);
\draw[gray,densely dotted]
    (5.1,-.55) -- (5.1,-2.45);

\draw[<->,blue!70!black,thick]
    (1.05,-2.45) --
    node[midway,below=3pt] {$\le r$ edges}
    (5.1,-2.45);

\end{tikzpicture}
\caption{Constructing a $w$--$z$ walk for $w\in W_i$
and $z\in L_i$. The resulting walk lies entirely in $W_i\cup\{z\}$ and has length at most $(r-1)+2+r=2r+1$.}
\label{fig:inner-outer-path}
\end{figure}

For $w\in W_i$ and $z\in W_i\cup L_i$, let $w'$ and $z'$ be vertices of $X_i$ nearest to $w$ and $z$, respectively. Note that $\operatorname{dist}_G(w,w')\leq r-1$, $\operatorname{dist}_G(z,z')\leq r$. Since $w'$ and $z'$ both belong to $X_i$, $\operatorname{dist}_{G[X_i]}(z',w')\leq 2$. The shortest path from $w$ to $w'$ lies entirely in $W_i$. Every vertex other than $z$ on the shortest path from $z$ to $z'$ is at distance at most $r-1$ from $X_i$ and hence belongs to $W_i$. The two paths can be joined via a path of length at most $2$ in $G[X_i]$. See Figure \ref{fig:inner-outer-path} for better understanding. Hence, 
$$
\operatorname{dist}_{G[W_i\cup\{z\}]}(w,z)\le \operatorname{dist}_G(w,w')+\operatorname{dist}_{G[X_i]}(w',z')+ \operatorname{dist}_G(z',z)\le 2r+1.
$$

Hence, to construct a candidate
$S_i$ containing $W_i$ and having induced diameter at most $2r+1$, it suffices to select a suitable subset of $L_i$.
For this purpose, we define a \emph{conflict graph} $H_i$ with vertex set $L_i$. Two distinct vertices $x,y\in L_i$
are adjacent in $H_i$ if and only if
$$
    \operatorname{dist}_{G[W_i\cup\{x,y\}]}(x,y)>2r+1.
$$
Thus, if $I_i$ is an independent set of $H_i$, then any
two vertices $x,y\in I_i$ can be connected by a path of
length at most $2r+1$ using only vertices of
$W_i\cup\{x,y\}$. Hence, $W_i\cup I_i$ induces a subgraph of diameter at most $2r+1$ in $G$.

\begin{lemma}
\label{lem:odd-layer-independence}
For every clique $K\subseteq X_i$, the set $B_G(K,r)\cap L_i$ is
independent in $H_i$.
\end{lemma}

\begin{proof}
Let $x$ and $y$ be distinct vertices of $B_G(K,r)\cap L_i$. Since $x,y\in L_i$, each is at distance exactly $r$ from $X_i$. Since $K\subseteq X_i$ and $x,y\in B_G(K,r)$, each is also at distance exactly $r$ from $K$. Choose shortest paths
$$
    (x=x_0,x_1,\ldots,x_r)
    \qquad\text{and}\qquad
    (y=y_0,y_1,\ldots,y_r),
$$
where $x_r,y_r\in K$.

For each $j\ge 1$, the suffix $(x_j,\ldots,x_r)$ reaches
$x_r\in K\subseteq X_i$ in $r-j\le r-1$ edges. Hence $x_j\in W_i=B_G(X_i,r-1)$. By similar argument, $y_j\in W_i$ for every $j\ge 1$. Thus the two paths lie entirely
in $W_i\cup\{x,y\}$.

Since $K$ is a clique, $\operatorname{dist}_G(x_r,y_r)\leq 1$. Follow the first path from $x$ to $x_r$, cross to $y_r$ if needed, and follow the second path in reverse from $y_r$ to $y$.
This gives a walk in $G[W_i\cup\{x,y\}]$ of length at most $r+1+r=2r+1$. Therefore $xy\notin E(H_i)$ by the definition of $H_i$. Since the pair $x,y$ was arbitrary, $B_G(K,r)\cap L_i$ is independent in $H_i$.
\end{proof}

Applying Lemma~\ref{lem:odd-layer-independence} to $A_i$ and $B_i$
shows that $B_G(A_i,r)\cap L_i$ and $B_G(B_i,r)\cap L_i$ are
independent in $H_i$. Also note that $B_G(A_i,r)\cap L_i$ and $B_G(B_i,r)\cap L_i$ cover $L_i$, because every vertex
of $L_i$ is within $r$ steps of some vertex of $X_i=A_i\cup B_i$. This implies that $H_i$ is a bipartite graph.

Since $H_i$ is bipartite,  a maximum independent set $I_i$ of $H_i$ can be computed in polynomial time using maximum bipartite matching and K\"onig's theorem. We then define our candidate as
$S_i=W_i\cup I_i$.

We claim that $G[S_i]$ has diameter at most $2r+1$. Consider any two distinct vertices $x,y\in S_i$. If at least one of them belongs to $W_i$, then, by the preceding discussion, there exists an $x$--$y$ path of
length at most $2r+1$ entirely within $S_i$.
Otherwise, both $x$ and $y$ belong to $I_i$.
Since $I_i$ is an independent set of $H_i$, the definition of $H_i$ guarantees an $x$--$y$ path of length at most
$2r+1$ in $G[W_i\cup\{x,y\}]$, which is a subgraph of $G[S_i]$. Thus, in either case,
$\operatorname{dist}_{G[S_i]}(x,y)\le 2r+1$.
Consequently, $S_i$ is a $(2r+1)$-club and hence also a $(2r+1)$-clique.

For every clique $K\subseteq X_i$, we have
$B_G(K,r)\subseteq W_i\cup L_i$. By
Lemma~\ref{lem:odd-layer-independence}, the set $B_G(K,r)\cap L_i$
is independent in $H_i$. Since $I_i$ is a maximum independent
set of $H_i$, it follows that
$$
\begin{aligned}
    |S_i|
    = |W_i|+|I_i| 
    \ge |B_G(K,r)\cap W_i|+|B_G(K,r)\cap L_i| 
    = |B_G(K,r)|.
\end{aligned}
$$

We now define the family of candidates as
$\mathcal{K}_G=
    \{S_i:1\le i\le m\}
    \cup
    \{B_G(v,r):v\in V\}$. By the preceding arguments, for every nonempty clique
$K$ of $G$, the family $\mathcal{K}_G$ contains a candidate of size at least $|B_G(K,r)|$. Moreover, every candidate
in $\mathcal{K}_G$ induces a subgraph of diameter at most $2r+1$ and is therefore a $d$-clique.

Since each conflict graph $H_i$ can be constructed using
breadth-first searches and a maximum independent set of
$H_i$ can be computed in polynomial time, the entire family
$\mathcal{K}_G$ can be constructed in polynomial time using
only the adjacency-list representation of $G$.

Hence we conclude with the following theorem.

\begin{theorem}
\label{thm:odd-adjacency-guarantee}
Let $G$ be a nonempty connected unit disk graph and let $d\ge 3$
be odd. Given the adjacency lists of $G$, there exists a polynomial-time algorithm that finds a $d$-clique of size at least
$\frac{5}{66}\operatorname{OPT}^{\mathrm{clq}}_d(G)$.
\end{theorem}

\begin{proof}
First compute the candidates $S_i$ and the radius-$r$ balls $B_G(v,r)$ for all $v\in V$. Then return a set of maximum cardinality among all these candidates. Each candidate induces a subgraph of diameter at most $d$, so the output is a $d$-clique.

By Theorem \ref{thm:odd-represented-algorithm}, there exists an edge $uv$ or vertex $x$ such that
$$
    |B_G(K_{uv},r)|
    \ge \frac{5}{66}\operatorname{OPT}^{\mathrm{clq}}_d(G) \quad \text{or}\quad |B_G(x,r)|
    \ge \frac{5}{66}\operatorname{OPT}^{\mathrm{clq}}_d(G).
$$
If the radius-$r$ ball $B_G(x,r)$ satisfies the bound, the returned set is at least as large as that ball, and we are done. Otherwise, some $B_G(K_{uv},r)$ satisfies the bound. By previous arguments, there exists a candidate $S_i\in \mathcal{K}_G$, such that $|S_i|\ge |B_G(K_{uv},r)|$, and the returned candidate is at least
as large as $S_i$.

The algorithm uses only the adjacency lists of $G$ and runs in polynomial time.
\end{proof}

Hence, if $d$ is even, we use the largest $\lfloor d/2\rfloor$-ball algorithm, and if $d$ is odd, we use the algorithm of Theorem~\ref{thm:odd-adjacency-guarantee}, to obtain a $13.2$-approximate solution for \dc.  

\section*{AI Statement}
ChatGPT (OpenAI, GPT-6 Astra) was used as a tool during the development of this work. In particular, it assisted in developing the probabilistic analysis based on eleven-terminal sampling, establishing the geometric crossing arguments for even $d$, and developing the approximation algorithm for the even case. Then the authors extended the odd $d$ case (both the cases, the bigger and smaller approximation ratio). Same model is also used to improve the exposition, prepare illustrations, and check the mathematical notation and formatting of the manuscript. The authors take full responsibility for the correctness, originality, and integrity of all results and proofs presented in this paper.

\bibliography{references}

\begin{thebibliography}{10}

\bibitem{ACL2025}
A.~Karim Abu-Affash, Paz Carmi, and Iliya Lisin.
\newblock Approximating {2-Clique} in unit disk graphs.
\newblock In {\em Proceedings of the 37th Canadian Conference on Computational Geometry}, pages 275--282, 2025.

\bibitem{ACMMS2018}
A.~Karim Abu-Affash, Paz Carmi, Anil Maheshwari, Pat Morin, Michiel Smid, and Shakhar Smorodinsky.
\newblock Approximating maximum diameter-bounded subgraph in unit disk graphs.
\newblock In {\em 34th International Symposium on Computational Geometry (SoCG 2018)}, volume~99 of {\em LIPIcs}, pages 2:1--2:12, 2018.

\bibitem{ACMMS2021}
A.~Karim Abu-Affash, Paz Carmi, Anil Maheshwari, Pat Morin, Michiel Smid, and Shakhar Smorodinsky.
\newblock Approximating maximum diameter-bounded subgraph in unit disk graphs.
\newblock {\em Discrete \& Computational Geometry}, 66(4):1401--1414, 2021.

\bibitem{AL2026}
A.~Karim Abu-Affash and Iliya Lisin.
\newblock {2-Cliques} in unit disk graphs are {3-Dominated}.
\newblock {\em Computational Geometry}, 134:102257, 2026.

\bibitem{Alba1973}
Richard~D. Alba.
\newblock A graph-theoretic definition of a sociometric clique.
\newblock {\em Journal of Mathematical Sociology}, 3(1):113--126, 1973.

\bibitem{ADMSS2018}
Yuichi Asahiro, Yuya Doi, Eiji Miyano, Kazuaki Samizo, and Hirotaka Shimizu.
\newblock Optimal approximation algorithms for maximum distance-bounded subgraph problems.
\newblock {\em Algorithmica}, 80(6):1834--1856, 2018.

\bibitem{BBT2005}
Balabhaskar Balasundaram, Sergiy Butenko, and Svyatoslav Trukhanov.
\newblock Novel approaches for analyzing biological networks.
\newblock {\em Journal of Combinatorial Optimization}, 10(1):23--39, 2005.

\bibitem{BatemanErdos1951}
Paul Bateman and Paul Erd{\H{o}}s.
\newblock Geometrical extrema suggested by a lemma of {Besicovitch}.
\newblock {\em The American Mathematical Monthly}, 58(5):306--314, 1951.

\bibitem{BLP2002}
Jean-Marie Bourjolly, Gilbert Laporte, and Gilles Pesant.
\newblock An exact algorithm for the maximum {$k$}-club problem in an undirected graph.
\newblock {\em European Journal of Operational Research}, 138(1):21--28, 2002.

\bibitem{CCJ1990}
Brent~N. Clark, Charles~J. Colbourn, and David~S. Johnson.
\newblock Unit disk graphs.
\newblock {\em Discrete Mathematics}, 86(1--3):165--177, 1990.

\bibitem{FKP2017}
Radoslav Fulek, Jan Kyn{\v c}l, and D{\"o}m{\"o}t{\"o}r P{\'a}lv{\"o}lgyi.
\newblock Unified {Hanani--Tutte} theorem.
\newblock {\em The Electronic Journal of Combinatorics}, 24(3):P3.18, 2017.

\bibitem{Luce1950}
R.~Duncan Luce.
\newblock Connectivity and generalized cliques in sociometric group structure.
\newblock {\em Psychometrika}, 15(2):169--190, 1950.

\bibitem{Mokken1979}
Robert~J. Mokken.
\newblock Cliques, clubs and clans.
\newblock {\em Quality \& Quantity}, 13(2):161--173, 1979.

\bibitem{PWB2014}
Jeffrey Pattillo, Yiming Wang, and Sergiy Butenko.
\newblock Approximating {2-Cliques} in unit disk graphs.
\newblock {\em Discrete Applied Mathematics}, 166:178--187, 2014.

\bibitem{PYB2013}
Jeffrey Pattillo, Nataly Youssef, and Sergiy Butenko.
\newblock On clique relaxation models in network analysis.
\newblock {\em European Journal of Operational Research}, 226(1):9--18, 2013.

\bibitem{RS2003}
Vijay Raghavan and Jeremy~P. Spinrad.
\newblock Robust algorithms for restricted domains.
\newblock {\em Journal of Algorithms}, 48(1):160--172, 2003.

\end{thebibliography}

\end{document}